\documentclass[10pt,twocolumn,amsmath,amssymb,aps,prl,showpacs,longbibliography,superscriptaddress]{revtex4-1}
\usepackage[latin9]{inputenc}
\usepackage{mathrsfs}
\usepackage{amsmath}
\usepackage{amssymb}
\usepackage{graphicx}
\usepackage{esint}

\makeatletter

\usepackage{amsfonts}
\usepackage{graphics}

\makeatother

\begin{document}
\title{Hybrid Site-Bond Magnetism in the Two-Dimensional Hubbard model}
\author{Zhao Liu}
\affiliation{Centre for Quantum Technology Theory, Swinburne University of Technology,
Melbourne 3122, Australia}
\author{Jia Wang}
\affiliation{Centre for Quantum Technology Theory, Swinburne University of Technology,
Melbourne 3122, Australia}
\author{Hui Hu}
\affiliation{Centre for Quantum Technology Theory, Swinburne University of Technology,
Melbourne 3122, Australia}
\author{Xia-Ji Liu}
\affiliation{Centre for Quantum Technology Theory, Swinburne University of Technology,
Melbourne 3122, Australia}
\date{\today}
\begin{abstract}
We reveal hybrid magnetism in the weakly interacting two-dimensional Fermi-Hubbard model by developing a form-factor resolved susceptibility framework. At noninteracting limit, for $0<|\mu/2t|<1$, the leading low-temperature static mode is an incommensurate hybrid spin-density wave (IHSDW), composed of both onsite spin-density and spin-bond components.  Remarkably, the spin-bond component dominates the hybrid mode, revealing an internal structure hidden from conventional onsite susceptibility. Upon including the Hubbard interaction, the IHSDW remains the leading instability over a broad parameter regime. Temperature and interaction can, however, drive two distinct incommensurate-to-commensurate evolutions: near $|\mu/2t|=0$, the instability evolves toward checkerboard antiferromagnetism, whereas near $|\mu/2t|=1$, it evolves toward a doubly-degenerate hybrid spin stripes. Our results disclose a richer magnetic structure in the two-dimensional Hubbard model and establish a general framework for diagnosing unconventional particle-hole instabilities.
\end{abstract}
\maketitle

\textit{Introduction--}The two-dimensional (2D) Fermi-Hubbard model is a paradigmatic model of correlated electrons, providing a minimal setting for Mott physics, magnetism, non-Fermi liquid behavior, and unconventional superconductivity  \citep{Hubbard1963, Kanamori1963, Arovas2022, Qin2021, Esslinger2010}. Beyond a limited set of rigorous results \citep{Yang1989, Yang1990, Lieb1989, Kubo1990, Thouless1965, Nagaoka1966, Tasaki1989, Mielke1991, Tasaki1992, Mielke1993}, much of our understanding relies largely on analytical approximations and numerical simulations \citep{Qin2021, Schulz1990, Igoshev2010, Xu2011, Bickers1989, Zanchi2000, Halboth2000, Yamase2016, Imada1989, Moreo1990, Huang2022, Xu2022, Xiao2023, Mai2022, Simkovic2022, Simkovic2024, White2003, Jiang2019, Zhang2025, Wietek2021, LeBlanc2015, Zheng2017, Qin2020,  Schafer2021, Xu2024}. This is particularly true away from half filling, where competing magnetic, charge, and pairing tendencies are central to the proposed connection to cuprate high-temperature superconductivity \citep{Bednorz1986, Anderson1987, Lee2006}.
At weak coupling, these electronic instabilities are commonly diagnosed from the divergence of the corresponding susceptibilities, which in Hubbard model are conventionally constructed from onsite charge- and spin-density operators. This choice is natural: the Hubbard $U$ acts locally and therefore directly enhances onsite particle-hole fluctuations. At half filling on a bipartite lattice, this onsite-centered description identifies checkerboard antiferromagnetism (AFM) as the leading magnetic instability. Upon doping, the commensurate peak splits into an incommensurate quartet around $(\pi, \pi)$, located along the axial directions $(\pi \pm \delta, \pi)$ and $(\pi, \pi \pm \delta)$ \citep{Bickers1989, Imada1989, Moreo1990}. Schulz analytically explained this structure in the low-doping, low-temperature, and noninteracting limit, and argued such incommensurability should evolve as $\delta = 2\arcsin\!\left(|\mu/2t|\right)$ for optimal local gap opening \citep{Schulz1990}. Within the same on-site picture, the Hubbard $U$ enhances the quartet, whose resulting instability is usually identified as an incommensurate spin density wave. 

In this work, we show that this conventional onsite-centered picture is incomplete. The locality of the Hubbard interaction does not require the resulting particle--hole order to be purely onsite: particle--hole fluctuations on bonds can hybridize with onsite ones, forming hybrid modes that are themselves enhanced by $U$. The incommensurate axial quartet provides a concrete realization of this mechanism. We find that it does not correspond to an incommensurate spin density wave, but an \emph{incommensurate hybrid spin density wave} (IHSDW) composed of both onsite spin-density and spin-bond components, with the latter dominant over a broad doping range. 

To uncover such hidden internal structure, we develop a unified form-factor-resolved susceptibility for general particle-hole bilinears in multisublattice systems, treating onsite, bond, and current orders in both charge and spin channels within a single eigenvalue problem. For the nearest-neighbor square-lattice Hubbard model, building on Schulz's argument \citep{Schulz1990}, we analytically establish the hybrid nature of the singular part of the irreducible susceptibility and numerically confirm its persistence in the full susceptibility over $0<|\mu/2t|<1$. Upon including interactions within the random-phase approximation (RPA), the IHSDW remains the leading instability over a broad parameter regime and undergoes two commensurate-incomensurate transitions toward checkerboard AFM near half filling and doubly-degenerate hybrid spin stripes near high doping. 

\begin{figure*}
\begin{centering}
\includegraphics[width=0.8\textwidth]{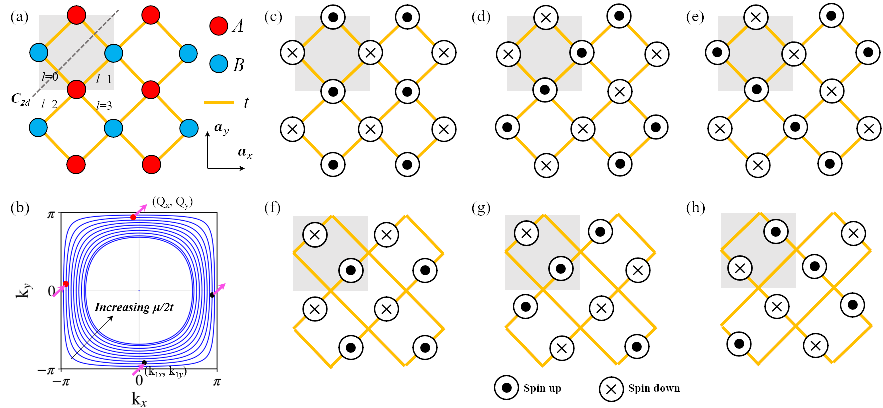} 
\end{centering}
\caption{(a) The unit cell (grey area) contains two sublattices (red and blue dot) and four NN bonds (yellow line): $\mathbf{d}^{AB}_{0} = \pmb{0}$, $\mathbf{d}^{AB}_{1} = \pmb{a}_x$, $\mathbf{d}^{AB}_{2} = -\pmb{a}_y$, $\mathbf{d}^{AB}_{3} = \pmb{a}_x -\pmb{a}_y$. Two-fold rotation $C_{2d}$ (dashed line) exists along the diagonal direction. (b) Fermi surfaces at 10 different $\mu/2t$ values: $0.1 \sim 0.9, 0.95$. Black (red) dots are the Kohn points (parity images) at $\mu/2t = 0.2$. Pink arrows are the corresponding Kohn vector. 
Real space visualization of representative onsite spin order corresponding to (c) $\hat{S}^{z}_{B_2}(\pmb{0})$, (d) $\hat{S}^{z}_{B_2}(\mathbf{Q}_c)$, (e) $\hat{S}^{z}_{A_2}(\mathbf{Q}_c)$; and spin bond order corresponding to (f) $\hat{D}^{z}_{E_2}(\pmb{0})$, (g) $\hat{D}^{z}_{E_2}(\mathbf{Q}_c)$, (h) $\hat{D}^{z}_{E_1}(\mathbf{Q}_c)$.}
\label{fig: Fig-1} 
\end{figure*}

\textit{Framework--}To resolve the internal structure of a particle--hole instability, we define the general particle-hole bilinear (GPHB):
\begin{equation}
\hat{n}^l_{\alpha p, \beta q}(\mathbf{q}) = \frac{1}{N} \sum_{\mathbf{k}} g^{pq}_{l}(\mathbf{k}) \hat{c}^{\dagger}_{\alpha p}(\mathbf{k}-\mathbf{q}) \hat{c}_{\beta q}(\mathbf{k})
\label{eq:general-particle-hole-bilinear}
\end{equation} 
where $\mathbf{k}, \mathbf{q}$ lie in the first Brillouin zone (FBZ), $N$ is the number of unit cells, $p, q$ label sublattices, $\alpha, \beta$ label spin. The form factor $g^{pq}_{l}(\mathbf{k}) = e^{i\mathbf{k}\cdot \mathbf{d}^{pq}_l}$ resolves the relative Bravais-cell displacement  $\mathbf{d}^{pq}_l$ of the particle--hole pair, with the reverse orientation satisfying $\mathbf{d}^{pq}_l = -\mathbf{d}^{qp}_l$. We retain onsite and nearest-neighbour (NN) bond bilinear here. The diagonal term $p = q$ gives the onsite component with $ l = 0$ and $\mathbf{d}^{pp}_{0} = \pmb{0}$, and Eq. (\ref{eq:general-particle-hole-bilinear}) reduces to the conventional onsite particle--hole bilinear. For $p \neq q$, it instead describes a directed NN bond. Without loss of generality, we chose $l = 0$ for an intracell NN bond, $\mathbf{d}^{pq}_{0} = \pmb{0} $, while $ l \neq 0$ labels intercell NN bond with $\mathbf{d}^{pq}_{l} \neq \pmb{0}$. Thus, the conventional onsite bilinear is recovered as a subspace of the GPHB basis, while the remaining form factors resolve its bond structure. 

The corresponding static susceptibility forms a Hermitian, positive semidefinite matrix $\pmb{\chi}(\mathbf{q})$ in this enlarged particle-hole space. At weak-coupling regime, interactions are incorporated within RPA through the matrix Dyson equation:
\begin{equation}
\pmb{\chi}(\mathbf{q}) = \frac{\pmb{\chi}^0(\mathbf{q})}{\pmb{I} + \pmb{V}(\mathbf{q}) \cdot \pmb{\chi}^0(\mathbf{q})} 
\label{eq:dyson-equation}
\end{equation}
where $\pmb{\chi}^0(\mathbf{q})$ and $\pmb{V}(\mathbf{q})$ are the irreducible susceptibility and interaction vertex matrices, $\pmb{I}$ the identity matrix. When finite, its largest eigenvalue $\lambda_{\mathrm{max}}$ identifies the dominant particle-hole fluctuation, while its eigenvector reveals the internal composition of the dominant mode. Upon increasing $U$, a divergent $\lambda_{\mathrm{max}}$ signals the loss of stability and identifies the leading instability within RPA. 

To identify the physical order associated by each eigenvector, we first combine oppositely oriented bond bilinears into bond ($\hat{D}, \hat{D}^z$) and current operators ($\hat{J}, \hat{J}^z$). A subsequent unitary transformation organizes the onsite, bond, and current operators according to the irreducible representations (irreps) of the lattice point group, yielding symmetry-adapted particle--hole bilinears (SAPHBs) that directly represent the physical fluctuation modes and leading instabilities. Technical definitions, conventions and basis transformation are given in the Appendix.

\begin{figure*}
\begin{centering}
\includegraphics[width=0.9\textwidth]{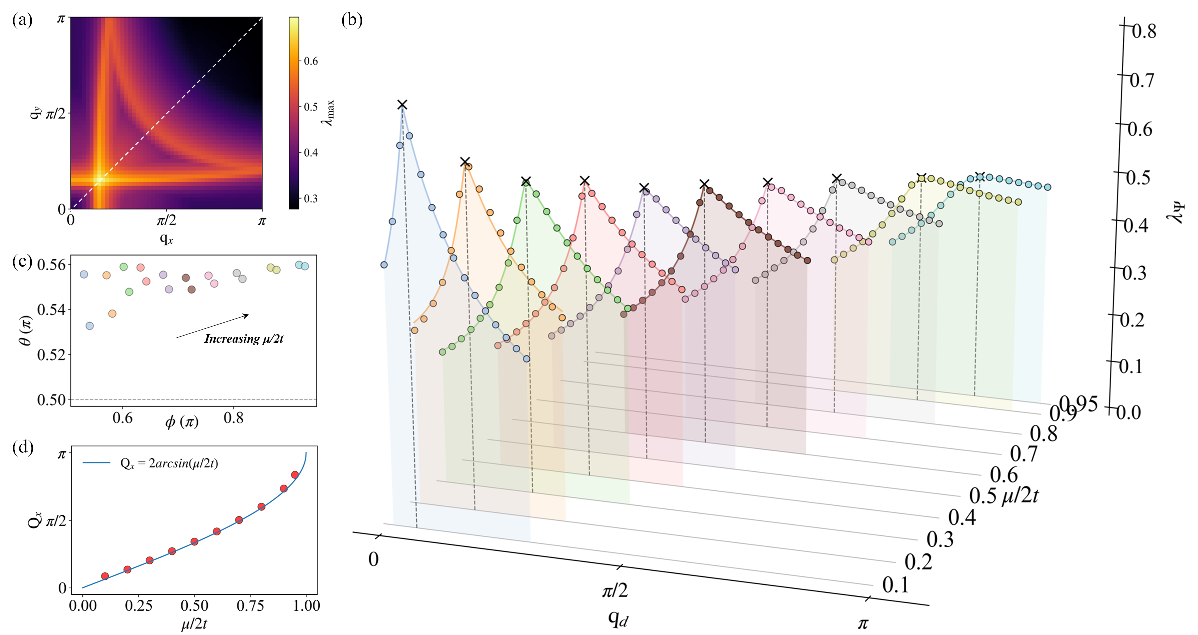} 
\end{centering}
\caption{Irreducible susceptibility at $T/t = 0.02$. (a) Distribution of $\lambda_{\mathrm{max}}$ at $\mu/2t = 0.2$.  (b) Calculated (dot) and fitted (curve) $\lambda_{\Psi}$ along the diagonal direction (while line in (a)) for different $\mu/2t$ values. The dashed line marks the position of fitted peak (symbol $\times$). (c) The $\theta$ and $\phi$ values for eigenvectors near the fitted peaks in (b). (d) Evolution of $\mathrm{Q}_x$ (position of fitted peaks in (b)) with respect to $\mu/2t$. The function $\mathrm{Q}_x = 2\arcsin(\mu/2t)$ is plotted to guide the eye.}
\label{fig: Fig-2} 
\end{figure*}

\textit{Model study--}The two-sublattice unit cell is shown in Fig. \ref{fig: Fig-1}(a), with $p=A, B$ and four oriented NN bonds labelled by $l=0, 1, 2, 3$. The point group is D$_{4}$ with five irreps $\Gamma = \{ A_{1/2}, B_{1/2}, E \}$, where $E$ is the doubly-degenerate irrep with component $E_1$ and $E_2$. 
The two onsite charge and spin bilinear can be organized as $\hat{n}_{A_1/B_1}(\mathbf{q}) = \frac{1}{\sqrt{2}}(\hat{n}^{0}_{AA}(\mathbf{q}) \pm \hat{n}^{0}_{BB}(\mathbf{q}))$ and  $\hat{S}^{z}_{A_2/B_2}(\mathbf{q}) = \frac{1}{\sqrt{2}}(\hat{S}^{0,z}_{AA}(\mathbf{q}) \pm \hat{S}^{0,z}_{BB}(\mathbf{q}))$. Similarly, the eight GPHBs on the four NN bonds give $\hat{D}_{A_1}(\mathbf{q})$,  $\hat{D}_{B_2}(\mathbf{q})$, $\hat{D}_{E}(\mathbf{q})$, $\hat{J}_{A_2}(\mathbf{q})$, $\hat{J}_{B_1}(\mathbf{q})$, $\hat{J}_{E}(\mathbf{q})$ in the charge channel, and $ \hat{D}^{z}_{A_2}(\mathbf{q})$,  $\hat{D}^{z}_{B_1}(\mathbf{q})$, $\hat{D}^{z}_{E}(\mathbf{q})$, $\hat{J}^{z}_{A_1}(\mathbf{q})$, $\hat{J}^{z}_{B_2}(\mathbf{q})$, $\hat{J}^{z}_{E}(\mathbf{q}) $ in the spin channel. Together, there are ten SAPHBs in each channel.  Fig. \ref{fig: Fig-1}(c)-(h) illustrate the orders most relevant below, where $\pmb{0}$ and $\mathbf{Q}_c$ represent the origin and $(\pi, \pi)$, respectively. 
In particular, $\hat{S}^{z}_{B_2}(\pmb{0})$ (Fig. \ref{fig: Fig-1}(c)) represent the checkerboard AFM, whereas $\hat{S}^{z}_{B_2}(\mathbf{Q}_c)$ and $\hat{S}^{z}_{A_2}(\mathbf{Q}_c)$ (Fig. \ref{fig: Fig-1}(d)-(e)) form the doubly-degenerate spin stripes. Their bond counterparts, $\hat{D}^{z}_{E_2}(\mathbf{Q}_c)$ and $\hat{D}^{z}_{E_1}(\mathbf{Q}_c)$ (Fig. \ref{fig: Fig-1}(g)-(h)), likewise form a doubly-degenerate pair, which we refer to as spin-bond stripes.  

In SAPHBs, the irreducible susceptibility is
\begin{equation}
\chi^0_{IJ}(\mathbf{q}) = \frac{1}{N} \sum_{\mathbf{k}} \sum_{uv} W^{uv}_{IJ}(\mathbf{k}, \mathbf{q}) L_{uv}(\mathbf{k}, \mathbf{q})
\label{eq:irreducible-susceptibility-matrix}
\end{equation} 
where $I, J = 1 \sim 10$ label $\hat{n}_{A_1}$, $\hat{n}_{B_1}$, $\hat{D}_{A_1}$,  $\hat{D}_{B_2}$, $\hat{D}_{E_1}$, $\hat{D}_{E_2}$, $\hat{J}_{A_2}$, $\hat{J}_{B_1}$, $\hat{J}_{E_1}$, $\hat{J}_{E_2}$ in the charge channel and spin channel follows analogously; $u , v$ label the two bands with the higher/lower band marked by `+/-'.  $L_{uv}(\mathbf{k}, \mathbf{q})$ is the band-resolved Lindhard kernel:
\begin{equation}
L_{uv}(\mathbf{k}, \mathbf{q}) = \frac{n_F(\varepsilon_v(\mathbf{k}- \mathbf{q})) - n_F(\varepsilon_u(\mathbf{k}))}{\varepsilon_u(\mathbf{k}) - \varepsilon_v(\mathbf{k}- \mathbf{q})}
\label{eq:Lindhard-kernel}
\end{equation}
where $n_F(x) = (1+e^{x/T})^{-1}$ is the Fermi-Dirac distribution, $\varepsilon_u(\mathbf{k})$ is the free-particle dispersion: $\varepsilon_{\pm}(\mathbf{k}) = \pm 4t |\cos \frac{k_x}{2} \cos\frac{k_y}{2}| -\mu$, here we set $t, \mu > 0$. Crucially, $L_{uv}$ is common to all susceptibility channels, so the internal structure of irreducible susceptibility is entirely encoded in the coherent-factor matrix $W^{uv}_{IJ}(\mathbf{k}, \mathbf{q})$ which possesses the following properties \citep{SI}: (i) for fixed $u, v, \mathbf{k}, \mathbf{q}$, it is rank-1 and positive semidefinite, satisfying $|W_{IJ}| = \sqrt{W_{II} W_{JJ}}$. Following (i), if both $W_{II}$ and $W_{JJ}$ achieve the maximal, then $|W_{IJ}|$ also reach the maximum. (iii) For the diagonal component $W^{uv}_{II}(\mathbf{k}, \mathbf{q})$, they are bounded by $\frac{1}{2}$ for $I = 1, 2$, 2 for $I = 3, 4, 7, 8$, and 1 for $I = 5, 6, 9, 10$. 

Although an analytically integration of Eq. (\ref{eq:irreducible-susceptibility-matrix}) is impossible in general,  its singular part can be evaluated via the Kohn anomaly analysis \citep{Kohn1959, Roth1966, Rice1970}. For NN hopping, the relevant Kohn anomaly is intraband, i.e.  $u = v = +$ here. According to Schulz's argument \citep{Schulz1990}, the Kohn points in the FBZ of this two-sublattice unit cell are $\left(\mathrm{k}_{1x}, \mathrm{k}_{1y}\right) = \left(\arcsin(\mu/2t),  \arcsin(\mu/2t)-\pi \right)$ and its parity image (black and red dots in Fig. \ref{fig: Fig-1}(b)), with the corresponding Kohn vector $\mathbf{Q} = \left(2\arcsin(\mu/2t), 2\arcsin(\mu/2t)\right)$ (pink arrow in Fig. \ref{fig: Fig-1}(b)). Evaluating the coherence factors at the Kohn points and Kohn vector gives:
\begin{equation}
\begin{split}
W^{+ +}_{1 1}(\mathbf{k}_1, \mathbf{Q}) &= \frac{1}{2}, \\
W^{+ +}_{3 3}(\mathbf{k}_1, \mathbf{Q}) &= 
W^{+ +}_{4 4}(\mathbf{k}_1, \mathbf{Q}) = \frac{1}{2}(\frac{\mu}{2t})^2, \\
W^{+ +}_{5 5}(\mathbf{k}_1, \mathbf{Q}) &= 1 - \frac{1}{2}(\frac{\mu}{2t})^2, \\
W^{+ +}_{6 6}(\mathbf{k}_1, \mathbf{Q}) &= 1 \\
\end{split}
\label{eq:W-Kohn-point}
\end{equation}
while the remaining diagonal components vanish \citep{SI}. The requirement $W_{5 5} \geq 0$ gives $|\mu/2t| \leq 1$. It is clear both $W_{1 1}$ and $W_{6 6}$ saturate their respective upper bounds, and $W_{6 6}$ has the largest value among all the ten components and is twice of $W_{1 1}$. As for the off-diagonal matrix elements in Eq. (\ref{eq:irreducible-susceptibility-matrix}), they describe the coupling between different modes. Because $I = 1 \sim 6$ and $I = 7 \sim 10$ are time-reversal even and odd, their coupling vanishes. Since the Kohn vector belongs to the high-symmetric path $\pmb{0}-\mathbf{Q}_c$ exhibiting $C_{2d}$, and $I = 1, 6$ are even while $I =2, 3, 4, 5$ are odd, $I =6$ is the only mode that can  couple with $I = 1$. According to property (ii), $|W_{16}|$ also reaches the maximum. Therefore, along $\pmb{0}-\mathbf{Q}_c$, the dominant singular contribution is confined to the $I = (1, 6)$ subspace. In the spin channel, this corresponds to the onsite mode $\hat{S}^{z}_{B_2}$ and the spin-bond mode $\hat{D}^{z}_{E_2}$. Thus, the Kohn anomaly is intrinsically contributed by a coupled site--bond spin fluctuation rather than a purely onsite spin-density fluctuation; moreover, the spin-bond weight should be larger than that of onsite spin-density.

This observation motivates us to define the normalized IHSDW at $\mathbf{q}_d = (\mathrm{q}_d, \mathrm{q}_d)$ ($0<\mathrm{q}_d<\pi$) as:
\begin{equation}
\hat{\Psi}\left(\mathbf{q}_d \right) = \cos\frac{\theta}{2} \hat{S}^{z}_{B_2}\left(\mathbf{q}_d\right) + \sin\frac{\theta}{2} e^{i\phi} \hat{D}^{z}_{E_2}\left(\mathbf{q}_d\right) 
\label{eq:IHSDW}
\end{equation}
with susceptibility eigenvalue $\lambda_{\mathrm{\Psi}}$. Here $\theta$ measures the relative site--bond composition and $\phi$ their relative phase: $\theta>\pi/2$ ($\theta<\pi/2$) corresponds to a spin-bond (onsite spin-density)   dominated IHSDW. The Kohn anomaly analysis therefore predicts a strongly hybrid, bond-dominated singular mode. Whether this mode remains the leading eigenmode of the \emph{full} susceptibility, which also contains the analytically uncontrolled regular part, is addressed numerically below \citep{Note-calculation}.

We first consider the noninteracting limit at low temperature, $T/t = 0.02$. Fig. \ref{fig: Fig-2}(a) shows $\lambda_{\mathrm{max}}$ of Eq. (\ref{eq:irreducible-susceptibility-matrix}) for $\mu/2t = 0.2$. A pronounced `+'-shaped structure develops around the incommensurate wave vector $\mathbf{q}_d \simeq (0.14\pi,0.14\pi)$. Along  the $\pmb{0}-\mathbf{Q}_c$ direction (white dashed line in Fig. \ref{fig: Fig-2}(a)), $\lambda_{\mathrm{max}}$ exhibits a sharp two-sided cusp at $\mathrm{q}_d \simeq  0.14\pi$, as shown in Fig. \ref{fig: Fig-2}(b). Eigenvector analysis shows that the leading mode throughout the vicinity of this cusp is the IHSDW defined in Eq. (\ref{eq:IHSDW}), i.e. $\lambda_{\mathrm{max}} = \lambda_{\mathrm{\Psi}}$. This behavior persists over the broad range $ 0.1\leq \mu/2t \leq0.95$, as illustrated in Fig. \ref{fig: Fig-2}(b). More importantly, the mixing angle satisfies $\theta>\pi/2$ near the incommensurate peaks as shown in Fig. \ref{fig: Fig-2}(c), demonstrating that the spin-bond component remains larger than the onsite spin-density component even after the regular part of the susceptibility is included. The numerical calculation therefore confirms the central prediction of the Kohn anomaly analysis: the leading response is not a conventional incommensurate spin density wave, but a bond-dominated IHSDW.

The momentum of the IHSDW provides a second quantitative test of the Kohn anomaly picture. To accurately extract the cusp position, an asymmetric generalized Lorentzian is applied to fitted these curves at different $\mu/2t$ values:
\begin{equation}
\lambda(\mathrm{q}_d) =  \lambda_{\mathrm{reg}} +
\begin{cases}
\frac{\lambda_{\mathrm{sing}}}{1+\left|\frac{\mathrm{q}_d-\mathrm{Q}_x}{\xi_2}\right|^{\Lambda}} &  \mathrm{q}_d < \mathrm{Q}_x \\
\frac{\lambda_{\mathrm{sing}}}{1+\left|\frac{\mathrm{q}_d-\mathrm{Q}_x}{\xi_1}\right|^{\Lambda}} &  \mathrm{q}_d \geq \mathrm{Q}_x \\
\end{cases}
\label{eq:generalized- Lorentzian-fitting}
\end{equation}
where $\lambda_{\mathrm{reg}}$, $\lambda_{\mathrm{sing}}$, $\mathrm{Q}_x$, $\xi_1$, $\xi_2$, and $\Lambda$ are constants to be determined. The fits, shown in Fig. \ref{fig: Fig-2}(b), reproduce the numerical data points with $R^2>0.999$. Remarkably, the extracted $\mathrm{Q}_x$, i.e. the position of peak, follows $\mathrm{Q}_x = 2\arcsin(\mu/2t)$ over nearly the entire interval $0 < \mu/2t < 1$ as shown shown in Fig. \ref{fig: Fig-2}(d). As far as we know, this is the first numerically confirmation of Schulz's argument \citep{Schulz1990} for such a broad range of chemical potential. Thus, the symmetry-adpated eigenvector reveals that the leading mode has a previously unresolved hybrid site--bond character.

\begin{figure}
\begin{centering}
\includegraphics[width=0.43\textwidth]{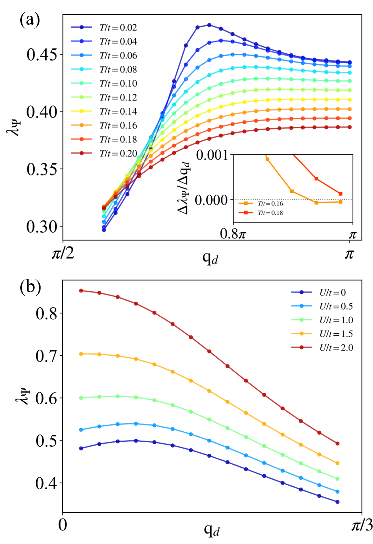} 
\end{centering}
\caption{(a) Evolution $\lambda_{\mathrm{\Psi}}$ with $T/t$ at $\mu/2t = 0.9$ and $U = 0$. Insert illustrates the finite difference at $T/t = 0.16, 0.18$.  (b) Evolution of $\lambda_{\mathrm{\Psi}}$ with $U/t$ at $\mu/2t = 0.1$ and $T/t = 0.2$.}
\label{fig: Fig-3} 
\end{figure}

\begin{figure*}
\begin{centering}
\includegraphics[width=0.9\textwidth]{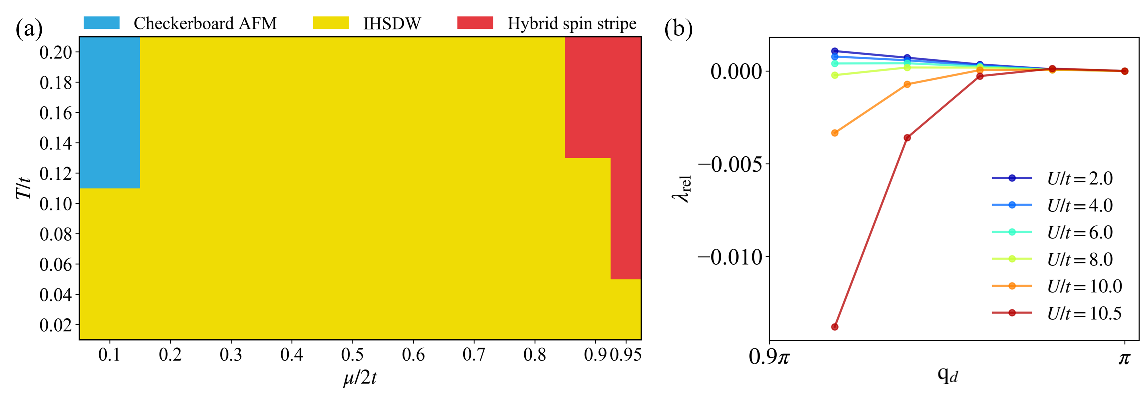} 
\end{centering}
\caption{(a) Leading instability diagram. The checkerboard AFM (blue) is shown in Fig. \ref{fig: Fig-1}(c), the four components of the doubly-degenerate hybrid spin stripe (red) is shown in Fig. \ref{fig: Fig-1}(d)-(e) and Fig. \ref{fig: Fig-1}(g)-(h). (b) Evolution of $\lambda_{\mathrm{rel}} = \frac{\lambda_{\mathrm{max}}(\mathrm{q}_d) - \lambda_{\mathrm{max}}(\mathbf{Q}_c)}{\lambda_{\mathrm{max}}(\mathbf{Q}_c)} $ with respect to $U$ near $\mathbf{Q}_c$, here $\mu/2t = 0.9$, $T/t=0.12$. }
\label{fig: Fig-4} 
\end{figure*}

Temperature provides a qualitatively different route for reorganizing the dominant magnetic mode. At $U = 0$, the IHSDW remains dominant over most the doped regime, but a distinct evolution occurs as $\mu/2t$ approaches unity. Fig. \ref{fig: Fig-3}(a) shows $\lambda_{\mathrm{\Psi}}(\mathrm{q}_d)$ at $\mu/2t = 0.9$ for $0.02 \leq T/t \leq 0.2$. With increasing temperature, the incommensurate cusp is progressively broadened and its maximum moves toward the commensurate point $\mathbf{Q}_c$. Above $T/t \simeq 0.18$, the maximum is locked at $\mathbf{Q}_c$ as shown in the insert of Fig. \ref{fig: Fig-3}(a), marking a temperature driven incommensurate-commensurate crossover of the leading mode. Importantly, such a crossover is accompanied by a change in degeneracy: the nondegenerate IHSDW evolves into a doubly-degenerate hybrid spin stripes composed of $\hat S^z_{A_2/B_2}(\mathbf{Q}_c)$ (see Fig. \ref{fig: Fig-1}(d)-(e)) and $\hat D^z_{E}(\mathbf{Q}_c)$ (see Fig. \ref{fig: Fig-1}(g)-(h)). The approach to this degeneracy produces an extended, nearly flat maximum of $\lambda_{\mathrm{max}}(\mathrm{q}_d)$ around $\mathbf{Q}_c$ for $0.10 \leq T/t  \leq 0.16$ in Fig. \ref{fig: Fig-3}(a). Thus, temperature does more than suppress the Kohn anomaly: it reorganizes the momentum and symmetry of the leading spin fluctuations, converting an incommensurate single mode into a commensurate doubly-degenerate stripe manifold.

Weak interactions drive a second, qualitatively distinct commensuration evolution near half filling. Although the onsite Hubbard interaction couples directly only to the onsite component, the IHSDW remains the leading mode over a substantial interaction range because its onsite and bond components are already strongly mixed in the irreducible susceptibility. Fig. \ref{fig: Fig-3}(b) shows the $\lambda_{\mathrm{\Psi}}(\mathrm{q}_d)$ for $\mu/2t = 0.1$ and $T/t = 0.2$ as $U/t$ increased from 0 to 2. The incommensurate peak is progressively enhanced and shifts toward the origin $\pmb{0}$. At this commensurate point, $S^z_{B_2}(\pmb{0})$ and $D^z_{E_2}(\pmb{0})$ belong to different irreps and are therefore decoupled from each other. This symmetry-enforced decoupling is crucial: the bond mode is not directly enhanced by the onsite Hubbard interaction, whereas the onsite spin mode is strongly amplified within RPA. Consequently, the hybrid incommensurate mode continuously loses its bond character as the peak approaches $\pmb{0}$, and the leading response ultimately becomes the pure $S^z_{B_2}(\pmb{0})$ mode, corresponding to checkerboard AFM (see Fig. \ref{fig: Fig-1}(a)). Interaction therefore drives an incommensurate-to-commensurate evolution that is fundamentally different from the temperature-driven stripe commensuration near $\mu/2t \simeq1$.

We finally determine the leading magnetic instabilities by increasing $U/t$ until $\lambda_{\mathrm{max}}$ of the RPA susceptibility $\pmb{\chi}^{z}(\pmb{q})$ diverges at different $\mu$ and $T$. The resulting instability diagram is shown in Fig. \ref{fig: Fig-4}(a), three regimes emerge. Over most of the $(\mu/2t, T/t)$ parameter space, the divergent mode is the IHSDW, demonstrating that the hybrid site--bond structure identified in the irreducible susceptibility survives interaction renormalization and becomes a genuine weak-coupling magnetic instability. Near half filling, however, the interaction-driven commensuration discussed above occurs before the divergence, and the leading instability becomes checkerboard AFM. At the opposite, high-doping side, thermal broadening favors commensurate at $\mathbf{Q}_c$, producing instead a doubly-degenerate hybrid spin-stripe instability. The phase diagram therefore contains two distinct routes out of the IHSDW: an interaction-assisted IHSDW--checkerboard-AFM transition near $\mu/2t =0$ and a temperature-assisted IHSDW--hybrid spin stripe transition near $\mu/2t =1$.

The distinction between these two routes is particularly transparent in their symmetry structure. The low-doping transition removes the bond component as the onsite AFM channel is selectively enhanced by $U$, whereas the high-doping transition increases the degeneracy of the leading mode from one to two. As a consequence, near the latter boundary the leading susceptibility develops an extended plateau around $\mathbf{Q}_c$ before diverging. An example is shown in Fig. \ref{fig: Fig-4}(b) for $\mu/2t = 0.9$ and $T/t=0.12$, where the nearly degenerate momentum manifold persists over a broad interval of $U$. Together with the temperature evolution in Fig. \ref{fig: Fig-3}(a), this behavior identifies the high-doping commensuration boundary as a regime of unusually broad and nearly degenerate magnetic fluctuations.  The enlarged phase space for electron scattering may weaken quasiparticle coherence and provide a possible route to non-Fermi-liquid behavior  \citep{Schmalian2004, Metlitski2010}, which can be confirmed via electronic self-energy calculation and lies beyond the present RPA analysis.

\textit{Discussion}--Particle-hole symmetry extends our results for $\mu/2t \in (0, 1)$ directly to $|\mu/2t| \in (0, 1)$. The IHSDW, however, does not rely on this symmetry: calculations including isotropic and anisotropic next-nearest neighbour hoppings show that its hybrid site--bond character persists after particle-hole symmetry is broken \citep{SI}. More broadly, the framework applies to general multisublattice systems and can be extended to multiorbital models by introducing an orbital index. Its central idea---resolving the internal form-factor structure of a collective eigenmode---can also be extended from particle--hole to particle--particle bilinears, providing a natural route to examine how hybrid magnetic fluctuations influence unconventional pairing \citep{Kohn1965, Berk1966}.

The predicted hybrid order calls for experimental confirmation. In quantum materials, its bond component may generate bond-centered spectroscopic signatures. In ultracold fermionic gas,  temperatures of order $T/t \sim 0.1$ are experimentally accessible \citep{Xu2025}, overlapping the regime where pronounced hybridization and commensuration occur in our calculations. Simultaneous measurements of onsite and bond-resolved spin correlations would directly test our predictions.

\begin{acknowledgments}
This research was supported by the Australian Research Council's (ARC)
Discovery Program, Grants Nos. DP240100248 (X.-J.L.), FT230100229
(J.W.), and DP240101590 (H.H.).
\end{acknowledgments}

\appendix
\section{GPHB basis expansion of $SU(2)$-invariant Hermitian interaction}
For an $SU(2)$-invariant Hermitian interaction, it can be expanded by the GPHB basis as 
\begin{widetext}
\begin{equation}
\hat{H}_{int} = \frac{1}{N} \sum_{\mathbf{q}} \sum_{l_1, l_2} \sum_{\alpha \beta \gamma \delta} \sum_{p q s t} (V_{l_1, l_2})^{\alpha p, \beta q}_{\gamma s, \delta t}(\mathbf{q}) \hat{n}^{l_1}_{\alpha p, \beta q}(\mathbf{q}) (\hat{n}^{l_2}_{\delta t, \gamma s}(\mathbf{q}))^{\dagger}
\label{eq:decomposition-of-interaction}
\end{equation}
where $\gamma, \delta$ label spin, $s, t$ label sublattice, and $l_1, l_2$ label bond degree of freedom, respectively. $(V_{l_1, l_2})^{\alpha p, \beta q}_{\gamma s, \delta t}(\mathbf{q})$ denotes the interaction vertex in the GPHB basis. In particular, the Hubbard interaction contributes only to the onsite sector,  $p = q$, $s = t$, $l_1 = l_2 = 0$. 

\section{Thermal susceptibility in GPHB basis}
The corresponding thermal susceptibility is defined by the connected imaginary-time correlation function:
\begin{equation}
(\chi_{l_1, l_2})^{\beta q, \alpha p}_{\delta t, \gamma s}(\mathbf{q}, \tau) = N
\langle \mathcal{T}_{\tau} \{e^{\hat{H}\tau} (\hat{n}^{l_1}_{\beta q, \alpha p}(\mathbf{q}))^{\dagger}e^{-\hat{H}\tau} \hat{n}^{l_2}_{\gamma s, \delta t}(\mathbf{q})  \} \rangle
\label{eq:susceptibility-matrix}
\end{equation}
\end{widetext}
where $\hat{H}$ is the full Hamiltonian of the system, $\mathcal{T}_{\tau}$ denote imaginary-time ordering, and $\langle \hat{O} \rangle$ is the thermal average of operator $\hat{O}$ in the grand canonical ensemble. We focus below on the static susceptibility obtained after integration over $0\leq\tau\leq\beta$.  In the noninteracting limit, the charge and spin responses originate from the same irreducible susceptibility $(\chi^0_{l_1, l_2})^{\beta q, \alpha p}_{\delta t, \gamma s}(\mathbf{q})$, while interactions distinguish the corresponding channels through their vertices. 

Packing the composite label $(l, \alpha p, \beta q)$ into a single index turns GPHB in Eq. (\ref{eq:general-particle-hole-bilinear}) into a vector, accordingly the interaction vertex in Eq. (\ref{eq:decomposition-of-interaction}) and the static susceptibility in Eq. (\ref{eq:susceptibility-matrix}) become the matrix $\mathbf{V}(\mathbf{q})$ and $\pmb{\chi}(\mathbf{q})$. In the Lehman spectral representation, it is straightforward to prove that $\pmb{\chi}(\mathbf{q})$ is Hermitian and positive semidefinite. Consequently, all its eigenvalues are real and non-negative, and the eigenvector associated with the largest eigenvalue ($\lambda_{\mathrm{max}}$) can be used to determine the dominant particle--hole fluctuation mode or instability at momentum $\mathbf{q}$.  Such an indexing also well keep the matrix structure of the Dyson equation in Eq. (\ref{eq:dyson-equation}). 

\section{Charge and spin susceptibility in GPHB basis}
What we want to measure is the charge and spin susceptibility, which can be obtained equally via Eq. (\ref{eq:dyson-equation}). First of all, the charge and spin channel particle-hole bilinear are obtained by contracting GPHB with identity and Pauli matrices ($\sigma^i$, $i=x,y,z$): $\hat{n}^l_{pq}(\mathbf{q}) = \sum_{\alpha \beta} \delta_{\alpha \beta} \hat{n}^l_{\alpha p, \beta q}(\mathbf{q}) $, $\hat{S}^{l, i}_{pq}(\mathbf{q}) = \sum_{\alpha \beta} \frac{\sigma^i_{\alpha \beta}}{2} \hat{n}^l_{\alpha p, \beta q}(\mathbf{q}) $. For an $SU(2)$-invariant system it is sufficient to consider the longitudinal spin channel ($i =z$). Correspondingly, the interaction vertex separates into charge and spin channels, $\pmb{V}^{ch}(\mathbf{q})$ and $\pmb{V}^{sp}(\mathbf{q})$, yielding the susceptibility matrices $\pmb{\chi}^{ch}(\mathbf{q})$ and $\pmb{\chi}^{sp}(\mathbf{q})$ through Eq. (\ref{eq:dyson-equation}). The charge and longitudinal spin susceptibility, defined based on  $\hat{n}^l_{pq}(\mathbf{q})$ and $\hat{S}^{l, z}_{pq}(\mathbf{q})$:
\begin{equation}
\begin{split}
(\chi^{c}_{l_1, l_2})^{q p}_{t s}(\mathbf{q}, \tau) &= \frac{1}{2} N \langle \mathcal{T}_{\tau} \{e^{\hat{H}\tau} (\hat{n}^{l_1}_{q p}(\mathbf{q}))^{\dagger}e^{-\hat{H}\tau} \hat{n}^{l_2}_{s t}(\mathbf{q})  \} \rangle \\
(\chi^{z}_{l_1, l_2})^{q p}_{t s}(\mathbf{q}, \tau) &= 2N \langle \mathcal{T}_{\tau} \{e^{\hat{H}\tau} (\hat{S}^{l_1, z}_{q p}(\mathbf{q}))^{\dagger}e^{-\hat{H}\tau} \hat{S}^{l_2, z}_{s t}(\mathbf{q})  \} \rangle \\
\end{split}
\label{eq:charge-spin-susceptibility}
\end{equation}
can be deduced from $\pmb{\chi}^{ch}(\mathbf{q})$ and $\pmb{\chi}^{sp}(\mathbf{q})$, respectively. Now we can pack $(l, p, q)$ into a single index $I$ and diagonalize the matrix $\pmb{\chi}^{c}(\mathbf{q})$ and $\pmb{\chi}^{z}(\mathbf{q})$ directly.

\section{Symmetry-adapted particle--hole bilinears}
The eigenvectors obtained in the directed-bond basis must be transformed into Hermitian operators. In the sublattice space, the hermitian $p = q$ bilinear recovers the conventional charge and spin densities, while the remaining non-hermitian $p \neq q$ terms should be further paired to give hermitian terms:
\begin{equation}
\begin{split}
\hat{D}^l_{pq}(\mathbf{q}) &= \frac{\hat{n}^l_{p q}(\mathbf{q}) + g^{pq}_l(\mathbf{q}) \hat{n}^l_{q p}(\mathbf{q}) }{\sqrt{2}}, \\
\hat{J}^l_{pq}(\mathbf{q}) &= \frac{\hat{n}^l_{p q}(\mathbf{q}) - g^{pq}_l(\mathbf{q}) \hat{n}^l_{q p}(\mathbf{q}) }{\sqrt{2}i}, \\
\hat{D}^{l, i}_{pq}(\mathbf{q}) &= \frac{\hat{S}^{l,i}_{p q}(\mathbf{q}) + g^{pq}_l(\mathbf{q}) \hat{S}^{l, i}_{q p}(\mathbf{q}) }{\sqrt{2}}, \\
\hat{J}^{l, i}_{pq}(\mathbf{q}) &= \frac{\hat{S}^{l, i}_{p q}(\mathbf{q}) - g^{pq}_l(\mathbf{q}) \hat{S}^{l, i}_{q p}(\mathbf{q}) }{\sqrt{2}i} \\
\end{split}
\label{eq:bond-current-operator}
\end{equation} 
Here $\hat{D}$, $\hat{J}$, $\hat{D}^{i}$, and  $\hat{J}^i$ denote charge-bond , charge-current, spin-bond, and spin-current operators, respectively. The form factor $g^{pq}_l(\mathbf{q})$ ensures the proper relation between opposite bond orientations at finite momentum. These four operators form a complete Hermitian basis distinguished by bond-center parity and time-reversal symmetry. 

These onsite, bond, and current operators should be further recombined according to irreps of the underlying lattice point group. The resulting SAPHBs are physical and used to identify the physical content of each susceptibility eigenmode. 

\section{Unitary transformation matrix for 2D square lattice}
In 2D square lattice, the basis transformation between SAPHBs and GPHBs in the charge channel is
\begin{equation}
\left[
\begin{array}
{c}
\hat{n}_{A_1}(\mathbf{q})   \\
\hat{n}_{B_1}(\mathbf{q})  \\
\hat{D}_{A_1}(\mathbf{q})   \\
\hat{D}_{B_2}(\mathbf{q})   \\
\hat{D}_{E_1}(\mathbf{q})   \\
\hat{D}_{E_2}(\mathbf{q})   \\
\hat{J}_{A_2}(\mathbf{q})  \\
\hat{J}_{B_1}(\mathbf{q})   \\
\hat{J}_{E_1}(\mathbf{q})   \\
\hat{J}_{E_2}(\mathbf{q})   \\
\end{array}
\right]
=\pmb{M}(\mathbf{q})
\left[
\begin{array}
{c}
\hat{n}^0_{AA}(\mathbf{q})  \\
\hat{n}^0_{BB}(\mathbf{q})   \\
\hat{n}^0_{AB}(\mathbf{q})   \\
\hat{n}^0_{BA}(\mathbf{q})   \\
\hat{n}^1_{AB}(\mathbf{q})  \\
\hat{n}^1_{BA}(\mathbf{q})   \\
\hat{n}^2_{AB}(\mathbf{q})   \\
\hat{n}^2_{BA}(\mathbf{q})   \\
\hat{n}^3_{AB}(\mathbf{q})  \\
\hat{n}^3_{BA}(\mathbf{q})   \\
\end{array}
\right]
\label{eq:basis-transformation-M}
\end{equation}
and the spin channel follows analogously. The unitary matrix $\pmb{M}(\mathbf{q})$ is 
\begin{widetext}
\begin{equation}
\pmb{M}(\mathbf{q}) =
\left[
\begin{array}
{cccccccccc}
\frac{1}{\sqrt{2}} &\frac{1}{\sqrt{2}} &0 &0 &0 &0 &0 &0 &0 &0 \\
\frac{1}{\sqrt{2}} &-\frac{1}{\sqrt{2}} &0 &0 &0 &0 &0 &0 &0 &0 \\
0 &0 &\frac{1}{2\sqrt{2}} &\frac{(g^{BA}_0(\mathbf{q}))^*}{2\sqrt{2}} &\frac{(g^{AB}_1(\mathbf{q}))^*}{2\sqrt{2}} &\frac{1}{2\sqrt{2}} &\frac{1}{2\sqrt{2}} &\frac{(g^{BA}_2(\mathbf{q}))^*}{2\sqrt{2}} &\frac{(g^{AB}_1(\mathbf{q}))^*}{2\sqrt{2}} &\frac{g^{AB}_2(\mathbf{q})}{2\sqrt{2}} \\
0 &0 &\frac{1}{2\sqrt{2}} &\frac{(g^{BA}_0(\mathbf{q}))^*}{2\sqrt{2}} &-\frac{(g^{AB}_1(\mathbf{q}))^*}{2\sqrt{2}} &-\frac{1}{2\sqrt{2}} &-\frac{1}{2\sqrt{2}} &-\frac{(g^{BA}_2(\mathbf{q}))^*}{2\sqrt{2}} &\frac{(g^{AB}_1(\mathbf{q}))^*}{2\sqrt{2}} &\frac{g^{AB}_2(\mathbf{q})}{2\sqrt{2}} \\
0 &0 &\frac{1}{2} &\frac{(g^{BA}_0(\mathbf{q}))^*}{2} &0 &0 &0 &0  &-\frac{(g^{AB}_1(\mathbf{q}))^*}{2} &-\frac{g^{AB}_2(\mathbf{q})}{2} \\
0 &0 &0 &0 &\frac{(g^{AB}_1(\mathbf{q}))^*}{2} &\frac{1}{2} &-\frac{1}{2} &-\frac{(g^{BA}_2(\mathbf{q}))^*}{2} &0 &0 \\
0 &0 &\frac{1}{2\sqrt{2}i} &-\frac{(g^{BA}_0(\mathbf{q}))^*}{2\sqrt{2}i} &-\frac{(g^{AB}_1(\mathbf{q}))^*}{2\sqrt{2}i} &\frac{1}{2\sqrt{2}i} &-\frac{1}{2\sqrt{2}i} &\frac{(g^{BA}_2(\mathbf{q}))^*}{2\sqrt{2}i} &\frac{(g^{AB}_1(\mathbf{q}))^*}{2\sqrt{2}i} &-\frac{g^{AB}_2(\mathbf{q})}{2\sqrt{2}i} \\
0 &0 &\frac{1}{2\sqrt{2}i} &-\frac{(g^{BA}_0(\mathbf{q}))^*}{2\sqrt{2}i} &\frac{(g^{AB}_1(\mathbf{q}))^*}{2\sqrt{2}i} &-\frac{1}{2\sqrt{2}i} &\frac{1}{2\sqrt{2}i} &-\frac{(g^{BA}_2(\mathbf{q}))^*}{2\sqrt{2}i} &\frac{(g^{AB}_1(\mathbf{q}))^*}{2\sqrt{2}i} &-\frac{g^{AB}_2(\mathbf{q})}{2\sqrt{2}i} \\
0 &0 &\frac{1}{2i} &-\frac{(g^{BA}_0(\mathbf{q}))^*}{2i} &0 &0 &0 &0  &-\frac{(g^{AB}_1(\mathbf{q}))^*}{2i} &\frac{g^{AB}_2(\mathbf{q})}{2i} \\
0 &0 &0 &0 &-\frac{(g^{AB}_1(\mathbf{q}))^*}{2i} &\frac{1}{2i} &\frac{1}{2i} &-\frac{(g^{BA}_2(\mathbf{q}))^*}{2i} &0 &0 \\
\end{array}
\right]
\label{eq:M-matrix}
\end{equation}
\end{widetext}


\begin{thebibliography}{50}
\bibitem{Note-calculation}
Momentum integrals over the FBZ are evaluated on a $400 \times 400$ $\mathbf{k}$ mesh. The susceptibility is sampled on a $50 \times 50$ $\mathbf{q}$ mesh in one quarter of the FBZ by utilizing the four-fold rotational symmetry.
\end{thebibliography}
\end{document}